# Vacuum-Rabi-like mode splitting in molecular aggregate-doped polymer thin films on transparent substrates using single-channel coherent perfect absorption

Mayu Hasegawa[1, a)], Kazuaki Nakata[1], Kyohei Yamashita[1], Takayoshi Kobayashi[2, 3, 4], Eiji Tokunaga[1, a)]

**AFFILIATIONS**

[1] Department of Physics, Faculty of Science, Tokyo University of Science, 1-3 Kagurazaka, Shinjuku-ku, Tokyo 162-8601, Japan

[2] Department of Electrophysics, National Yang Ming Chiao Tung University, Hsinchu 300, Taiwan

[3] Brain Life Support Center, The University of Electro-Communications, Chofu, Tokyo 182-8585, Japan

[4] Organization for Research Promotion, Tokyo University of Science, Tokyo 162-8601, Japan

[a)] Authors to whom correspondence should be addressed: 1225705@ed.tus.ac.jp and eiji@rs.tus.ac.jp.

## Abstract

We observed vacuum-Rabi-like mode splitting in a 1230 nm thick polyvinylpyrrolidone (PVP) film containing J-aggregates of tetraphenylporphyrin tetrasulfonic acid (TPPS) on a transparent $MgF_2$ substrate. The single-channel coherent-perfect-absorption (SCCPA) resonance was attained using total internal reflection under near-grazing incidence. For s-polarized incident light, an energy splitting of about 160 meV was observed when the bare SCCPA mode was resonant with the J-aggregate excitonic transition around 492 nm. This splitting exceeds the linewidth-based strong-coupling threshold by a factor of approximately 2.1. The Lorentz–Fresnel model qualitatively reproduced the two-dip spectral structure, and calculations in which the film thickness was varied showed anticrossing of the split resonance dips. Together, these results support an interpretation of the observed splitting in terms of strong coupling between the SCCPA resonance mode and the J-aggregate exciton in a single-layer polymer film on a transparent substrate without metal mirrors or dielectric multilayers.

---

## I. Introduction

Coherent perfect absorption (CPA) is a phenomenon in which interference is used to efficiently couple incident light into an absorber, and its applications in various forms of optical control, including optical switching, have been extensively studied.[1–10] To date, various configurations have been proposed, including CPA control via optical or magnetic fields in resonators containing atoms,[2, 3] resonators using total reflection mirrors,[4–6] and CPA utilizing second-order nonlinear crystals.[7] Meanwhile, we have previously reported in Ref. 11 that SCCPA using incoherent white light can be realized in an undoped PVP thin film on a transparent substrate by utilizing total reflection at the film interface. In the case of strong coupling between optical resonant modes and material excitations, exciton polaritons are formed through the hybridization of the two, resulting in polaritonic mode splitting.[12] In systems combining CPA with strong coupling, the formation of polaritons using quasi-bound states in the continuum (quasi-BICs)[9, 10] and plasmonic structures[13, 14] has also been reported, and CPA conditions have been shown to exist for each of the split polaritonic modes.[15] Furthermore, significant Rabi splitting reaching 260 meV[16] and 400 meV[17] has been reported in polymer microcavities doped with dye molecules. In particular, J-aggregates possess high oscillator strength due to collective exciton states arising from intermolecular exciton interactions, enabling large Rabi splitting even in resonators with relatively low Q-factors.[18, 19] Strong light–matter coupling has also been demonstrated in molecular thin films on silicon substrates through leaky modes arising from dielectric mismatch, without external optical cavities.[20] In this study, we investigate vacuum-Rabi-like mode splitting in a single-layer TPPS-doped PVP film on a transparent $MgF_2$ substrate using an SCCPA resonance formed by total internal reflection under near-grazing incidence. We evaluate the experimentally observed splitting using a linewidth-based criterion and the Lorentz–Fresnel model, analyze the calculated thickness-dependent anticrossing, and examine the SCCPA phase condition at the split resonance wavelengths.

## II. Experimental and Computational Methods

The SCCPA resonance in this structure was described using the model developed in a previous study.[11] As shown in Figure 1(a), in a system consisting of a high-refractive-index thin film, a low-refractive-index substrate, and air, the thin film forms a Fabry–Pérot resonator, thereby enabling SCCPA in the thin film via total internal reflection. Let the substrate on the incident side be 0, the thin film of thickness $d$ be 1, and the surrounding medium be 2; let the refractive index of each be $n_0(real), n_1 = n + i\kappa, n_2(real)$, the angle of incidence (angle of refraction) be $\theta_0, \theta_1, \theta_2$, the wave number of the incident light in a vacuum be $k$, and the phase shift in the thin film be $\Phi = kn_1 d\cos\theta_1 = p + iq$. Then, the complex amplitude reflectance $r$ for a single-layer film, taking into account multiple reflections, is given by $r = \frac{r_{01}+r_{12}e^{2i\Phi}}{1+r_{01}r_{12}e^{2i\Phi}}$. When $n_1 = n + i\,\kappa$, $r_{01}$ is complex; due to total internal reflection, $r_{12}$ is also complex and satisfies $|r_{12}| < 1$ under the total-internal-reflection conditions considered here. To satisfy $r_{01} + r_{12}e^{2i\Phi} = 0$ and achieve CPA, both the amplitude condition $|r_{01}| = |r_{12}|\,e^{-2q}$ and the phase relation $\Phi_{01} = \Phi_{12} + 2p + (2m + 1)\pi$ must be satisfied simultaneously.[11] The conditions for realizing SCCPA using total internal reflection in nearly transparent dielectric materials are detailed in Refs. 11 and 21. The optical response of the TPPS-doped PVP film was modeled using Lorentz oscillators. The complex dielectric function $\varepsilon(\omega)$ is expressed as

$$\varepsilon(\omega) = \varepsilon_b(\omega) + \varepsilon_0 \sum_{j=1}^{l} \frac{\Omega_{T,j}^2}{\omega_{0,j}^2 - \omega^2 - i\omega\Gamma_j} \tag{1}$$

Here, $\varepsilon_0$ is the vacuum permittivity and $\varepsilon_b(\omega)$ is the background permittivity. The index $j$ labels the $l = 4$ Lorentz oscillators centered near 423, 492, 680, and 710 nm. For each oscillator $j$, $\omega_{0,j}$ and $\Gamma_j$ are the resonance frequency and damping constant, respectively, and $\Omega_{T,j}^2 = \omega_{L,j}^2 - \omega_{0,j}^2$ is the oscillator-strength parameter. The frequency parameter $\omega_{L,j}$ is used to specify the oscillator strength.

The wavelength-dependent refractive index of undoped PVP was taken from Ref. 11 and used in the bare-mode calculations. The background relative permittivity was taken to be the square of the refractive index of undoped PVP. The Lorentz oscillator parameters were adjusted to reproduce the measured normal-incidence transmittance and reflectance at an incidence angle of 5° shown in Fig. 2(b). The complex refractive index was calculated as $n + i\kappa = \sqrt{\varepsilon/\varepsilon_0}$ over the entire wavelength range including the vicinity of the resonance. We applied the obtained $n(\lambda)$ and $\kappa(\lambda)$ to Fresnel’s theory of multiple reflections to calculate the reflection spectrum under SCCPA conditions. In this simulation, we did not explicitly introduce a quantum electrodynamic light–matter coupling Hamiltonian. Because the Lorentz oscillator model describes the resonant absorption and dispersion of material oscillators through a complex dielectric function, introducing it into Fresnel multiple-reflection calculations allows for a classical description of the normal-mode splitting associated with the interaction between optical resonance modes and material oscillators. The fact that the linear optical response corresponding to vacuum-Rabi splitting can also be described by such a classical picture has been reported by Zhu et al. and Weisbuch et al.[22, 23] Based on this approach, we analyzed the interaction between the SCCPA resonance mode and the TPPS J-aggregate exciton using the Lorentz–Fresnel model.

Measurements were performed using an optical system identical to that described in Ref. 11, as shown in Fig. 1(b). White light from a laser-driven light source (LDLS) was incident through one side face of the $MgF_2$ substrate as s- or p-polarized light. After multiple reflections in the polymer film, the light exited through the opposite side face of the substrate and was detected using the coupled system of a polychromator and a CCD camera.[11, 21] The measurement wavelength range was 277.6–861.3 nm, and the wavelength resolution was 5.4 nm at 546 nm. The coating solution was prepared using 1200 mg of polyvinylpyrrolidone K25 (PVP; FUJIFILM Wako Pure Chemical Corporation) and 240 mg of tetraphenylporphyrin tetrasulfonic acid (TPPS; Tokyo Chemical Industry Co., Ltd.) in 10 mL of methanol. The materials were used without further purification. The film was deposited by dip coating on a 20 mm × 20 mm × 5 mm $MgF_2$ substrate purchased from OHYO KOKEN KOGYO Co., Ltd. The wavelength dependence of the refractive indices of $MgF_2$ and PVP is reported in Ref. 11. The withdrawal speed was empirically adjusted within the range of 4.04–4.08 mm/s to improve film-thickness uniformity [Fig. 2(a)].

Figure 2(b) shows the measured and calculated transmittance at normal incidence and absolute reflectance at an incidence angle of 5° for the TPPS-doped PVP film. Optical fitting using the Lorentz oscillator model determined the film thickness to be 1230 nm, and the refractive index $n_{tpps}$ and the extinction coefficient $\kappa_{tpps}$ were calculated from the obtained complex dielectric function [Fig. 2(c)]. As shown in Fig. 2(b), transmittance dips associated with J-aggregate and H-aggregate absorption spectra were observed at 492 nm (2.52 eV) and 423 nm, respectively.[24]

## III. Results and Discussion

Figures 3(a) and 3(b) show the calculated SCCPA reflection spectra for s-polarized and p-polarized light, respectively, for a thin film consisting solely of undoped PVP with a thickness of 1230 nm and an incident angle of $\theta_{air} = 88°$ [Fig. 1(a)]. The SCCPA resonance of the undoped PVP film is used as the bare SCCPA mode in this study. For comparison, the transmittance of the TPPS-doped PVP film used in this experiment is overlaid on these spectra. As shown in Fig. 3(a), for s-polarized light, the SCCPA resonance mode of the PVP thin film resonates with the TPPS J-aggregate exciton at 492 nm (2.52 eV). By contrast, for p-polarized light, as shown in Fig. 3(b), there is a detuning between the SCCPA resonance mode and the J-aggregate exciton.

For the TPPS-doped PVP film, the measured normalized reflection spectra and calculated SCCPA reflectance spectra for s-polarized and p-polarized light at $\theta_{air} = 88°$ are shown in Figures 4(a) and (b). The reflected light intensity accumulated over 1000 measurements was divided by the reference light intensity transmitted between the side faces of the $MgF_2$ substrate. The resulting spectrum was then normalized to its maximum value. Furthermore, CPA calculations were performed by taking into account the wavelength dependence of the refractive index and the extinction coefficient [Fig. 2(c)], which were determined to reproduce the transmission and reflection spectra shown in Fig. 2(b). For p-polarized light, an effective refractive-index anisotropy ($n_e = n_o - 0.010$) was introduced phenomenologically to reproduce the measured resonance position [Figs. 3(b) and 4(b)]. Refractive-index anisotropy in SCCPA systems has also been investigated in Ref. 21. The microscopic origin of this correction is not discussed in this study, and the results for p-polarized light are presented as a qualitative comparison. For s-polarization, the calculated SCCPA reflectance spectrum exhibits two dips at 2.411 and 2.604 eV, on either side of the J-aggregate exciton resonance at approximately 2.52 eV. The measured spectrum also exhibits two dips at 2.435 and 2.596 eV, corresponding to an energy splitting of approximately 160 meV. Thus, the Lorentz–Fresnel model qualitatively reproduces the observed spectral splitting. Although two resonance dips were also observed for p-polarized light [Fig. 4(b)], the bare SCCPA mode was detuned from the J-aggregate exciton [Fig. 3(b)]. Therefore, in the following, we quantitatively evaluate the strong-coupling conditions for s-polarized light, for which the resonance conditions are clearly satisfied. For s-polarization, if we define the energy splitting between the two observed dips as $\hbar\Omega_R$, the condition for strong coupling is that $\hbar\Omega_R$ must exceed the average of the linewidths of the resonant mode (CPA dip) and the material oscillator (J-aggregate exciton), i.e., $\hbar\Omega_R > \frac{\gamma_{ex}+\gamma_{ph}}{2}$.[25] The linewidths $\gamma_{ex}$ and $\gamma_{ph}$ were determined as the full widths at half maximum (FWHMs) of the transmittance dip associated with J-aggregate absorption in the measured normal-incidence transmittance spectrum and the SCCPA reflectance dip in the calculated spectrum of the undoped PVP film, respectively. The spectra were analyzed on a photon-energy scale, $E = \frac{hc}{\lambda}$. The FWHMs were evaluated from the two half-depth crossings of each dip after subtraction of a local linear baseline connecting the shoulders on either side of the dip.

For s-polarization, as shown in Fig. 3(a), the J-aggregate and CPA dips overlap at 492 nm; therefore, the energy splitting of 160 meV observed in Fig. 4(a) was used as $\hbar\Omega_R$ for this evaluation. Compared to the strong-coupling threshold $\frac{\gamma_{ex}+\gamma_{ph}}{2} \approx$ 78 meV, which is derived from the linewidth $\gamma_{ex} \approx$ 91 meV of the J-aggregate exciton and the linewidth $\gamma_{ph} \approx$ 64 meV of the SCCPA resonance mode in a PVP thin film undoped with TPPS, $\hbar\Omega_R$ = 160 meV is approximately 2.1 times this threshold. Based on the above, the 160 meV spectral splitting observed for s-polarized light satisfies the linewidth-based strong-coupling criterion.

Next, we examine whether the observed splitting is consistent with hybridization between the SCCPA resonance mode and the J-aggregate exciton. Fresnel reflection calculations using the complex refractive index obtained from the Lorentz oscillator model qualitatively reproduced the two-dip spectral structure observed experimentally [Fig. 4(a)]. Near the Lorentz oscillator resonance, the extinction coefficient, $\kappa$, associated with optical absorption increases, while the real part of the refractive index, $n$, varies significantly due to anomalous dispersion. Since the propagation phase within the film is approximately given by $2p \approx 4\pi nd\cos\theta_1/\lambda$, this variation in $n$ modifies the SCCPA phase condition, leading to a split structure consisting of two resonance modes. These results indicate that the observed splitting can be classically described as normal-mode splitting associated with the interaction between the material resonance and the SCCPA resonance mode.[22, 23]

Figure 5 shows the calculated resonance energies when the detuning between the bare SCCPA mode and the J-aggregate exciton is varied by changing the film thickness for s-polarized light. In these calculations, only the film thickness was varied, while all other model parameters and the incidence angle were kept fixed. For each film thickness, the energies of the two reflectance dips arising from the splitting of the SCCPA resonance were extracted from the calculated reflection spectrum and assigned to the higher-energy branch $E_+$ and the lower-energy branch $E_-$. The bare SCCPA mode of the undoped PVP thin film shifts toward the low-energy side as the film thickness increases, resonating with the J-aggregate exciton at a film thickness of 1230 nm. The upper branch ($E_+$) and lower branch ($E_-$) exhibit a clear anticrossing feature near the zero-detuning condition, consistent with hybridization between the SCCPA resonance and the J-aggregate exciton. Together with the experimentally observed splitting and the linewidth-based evaluation, this calculated anticrossing supports a strong-coupling mechanism. Therefore, the observed splitting can be interpreted as vacuum-Rabi-like mode splitting associated with the interaction between the SCCPA resonance and the J-aggregate exciton.

To evaluate the SCCPA phase condition for the two split resonances, we analyzed the region enclosed by the red dotted line in Fig. 4(a). Table I shows the results of the SCCPA phase-condition calculations at the calculated resonance wavelengths: 492 nm for the undoped PVP thin film and 476 nm and 514 nm for the TPPS-doped PVP thin film.

Table I. Evaluation of the SCCPA Phase Condition

| | TPPS-undoped | TPPS-doped | |
|---|---|---|---|
| Wavelength | 492 nm | 476 nm | 514 nm |
| $\Phi_{01}$ [rad] | -3.141 | -3.139 | -3.140 |
| $\Phi_{12}$ [rad] | -1.934 | -1.961 | -1.895 |
| $p$ [rad] | 10.339 | 10.441 | 10.353 |
| $m$ | -3.983 | -4.011 | -3.994 |

As shown in Table I, the calculated values of m were approximately −4 at 492 nm for the undoped PVP thin film and at 476 nm and 514 nm for the TPPS-doped PVP thin film; these values are close to the integer values required by the SCCPA phase condition. Therefore, the calculations indicate that the two resonance modes that appeared after splitting are both consistent with the SCCPA phase condition.

The approximately 160 meV splitting observed for s-polarized light is within the range of Rabi splitting (100–250 meV) reported for Ag–Ag microcavities containing J-aggregates.[18] This result demonstrates that substantial exciton–photon spectral splitting can also be achieved using an SCCPA resonance supported by a single polymer film on a transparent substrate, providing a distinct optical configuration for light–matter coupling.

## IV. Conclusions

In this study, we observed an energy splitting of approximately 160 meV for s-polarized incident light in a single-layer PVP film doped with TPPS J-aggregates on a transparent $MgF_2$ substrate. The observed splitting exceeded the linewidth-based strong-coupling threshold, and the Lorentz–Fresnel model qualitatively reproduced the splitting structure. Calculations with varying film thickness showed anticrossing of the split resonance dips, while the phase analysis showed that both split resonances were consistent with the SCCPA phase condition. Together, these results support interpreting the observed splitting as vacuum-Rabi-like mode splitting associated with strong coupling between the SCCPA resonance mode and the J-aggregate exciton in a single-layer film on a transparent substrate without metal mirrors or dielectric multilayers.

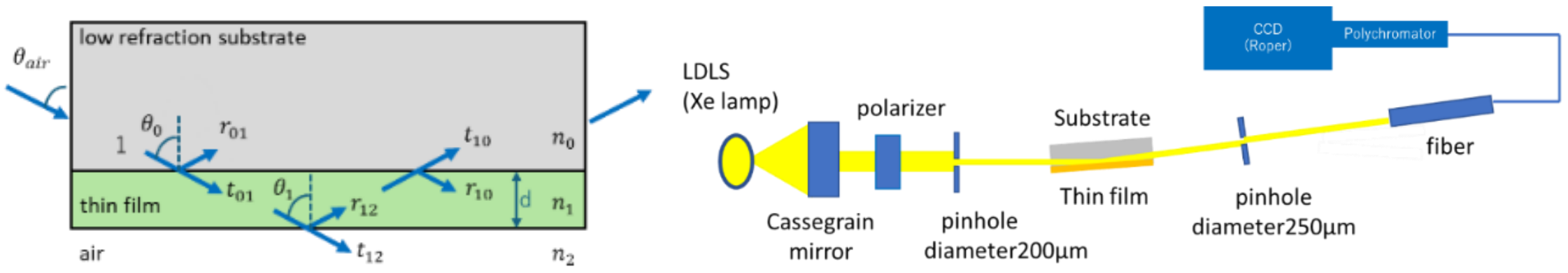

Fig.1 (a)SCCPA sample structure. (b) Experimental setup.

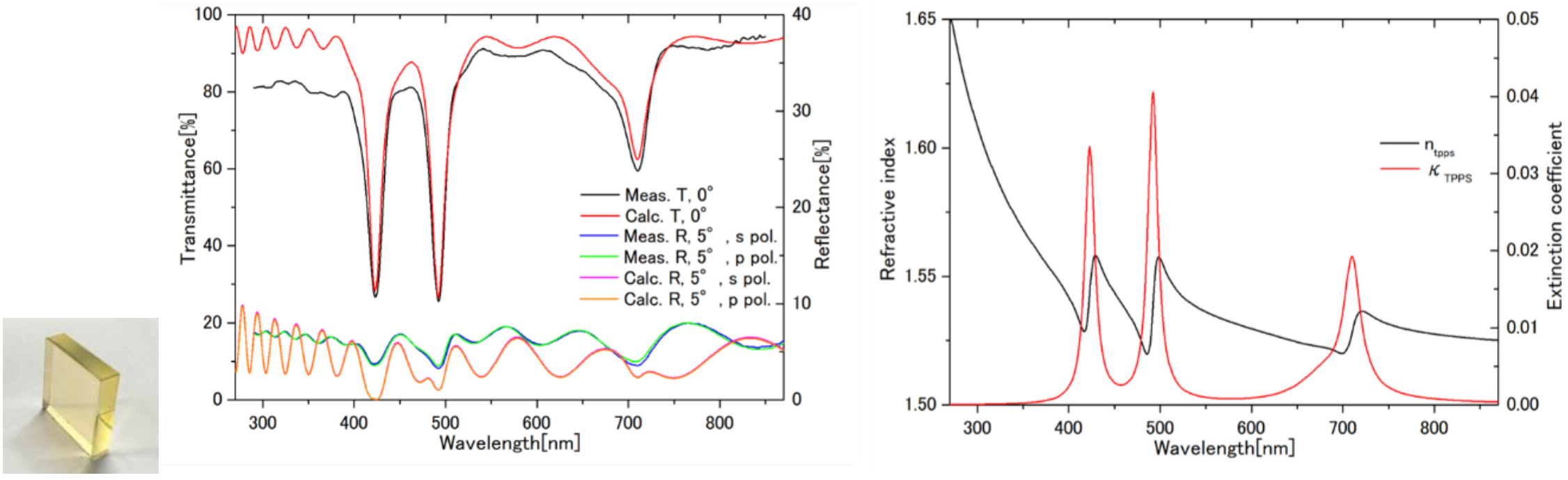

(a) (b) (c)

Fig. 2. (a) Photograph of the TPPS-doped PVP polymer thin film deposited on an $MgF_2$ substrate via dip-coating.

(b) Measured and calculated spectra of the normal-incidence transmission and the absolute reflection at a 5° incidence angle for the (PVP + TPPS) / $MgF_2$ system. The calculated reflectance spectra for s and p polarizations nearly overlap owing to the near-normal incidence (5°).

(c) Complex refractive index spectra ($n$ and $\kappa$) of the TPPS-doped PVP film determined using the Lorentz oscillator model.

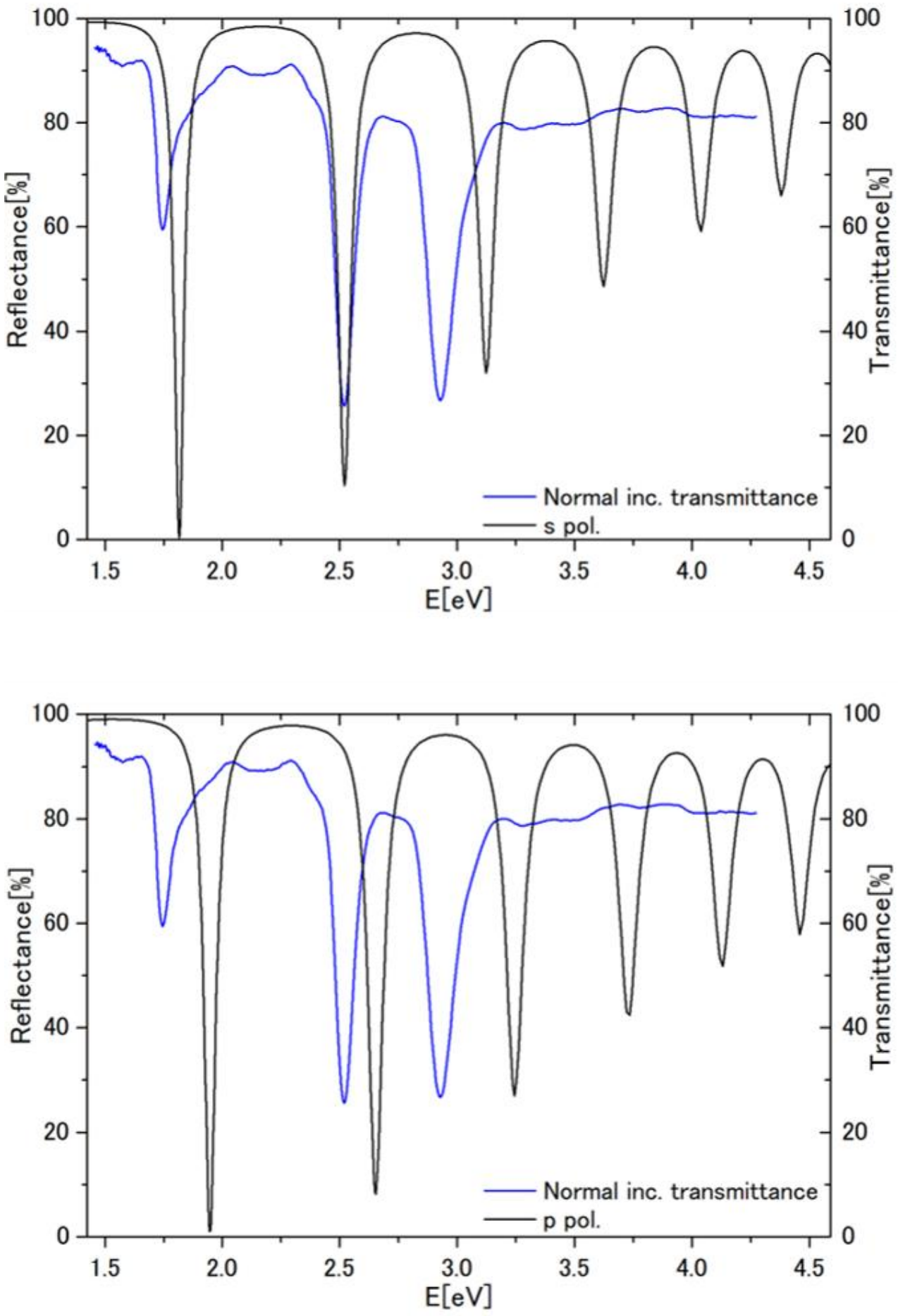

Fig. 3. Measured normal-incidence transmittance of the TPPS-doped PVP film on an $MgF_2$ substrate and calculated SCCPA reflectance spectra of the undoped PVP film for (a) s- and (b) p-polarized light. The reflectance spectra were calculated at an incidence angle of $88°$ and a film thickness of 1230 nm. For s-polarization, the bare SCCPA mode and the J-aggregate exciton are resonant at 492 nm, whereas they are detuned for p-polarization. Refractive-index anisotropy, $(n_e = n_o - 0.010)$, was included in the p-polarized calculation.

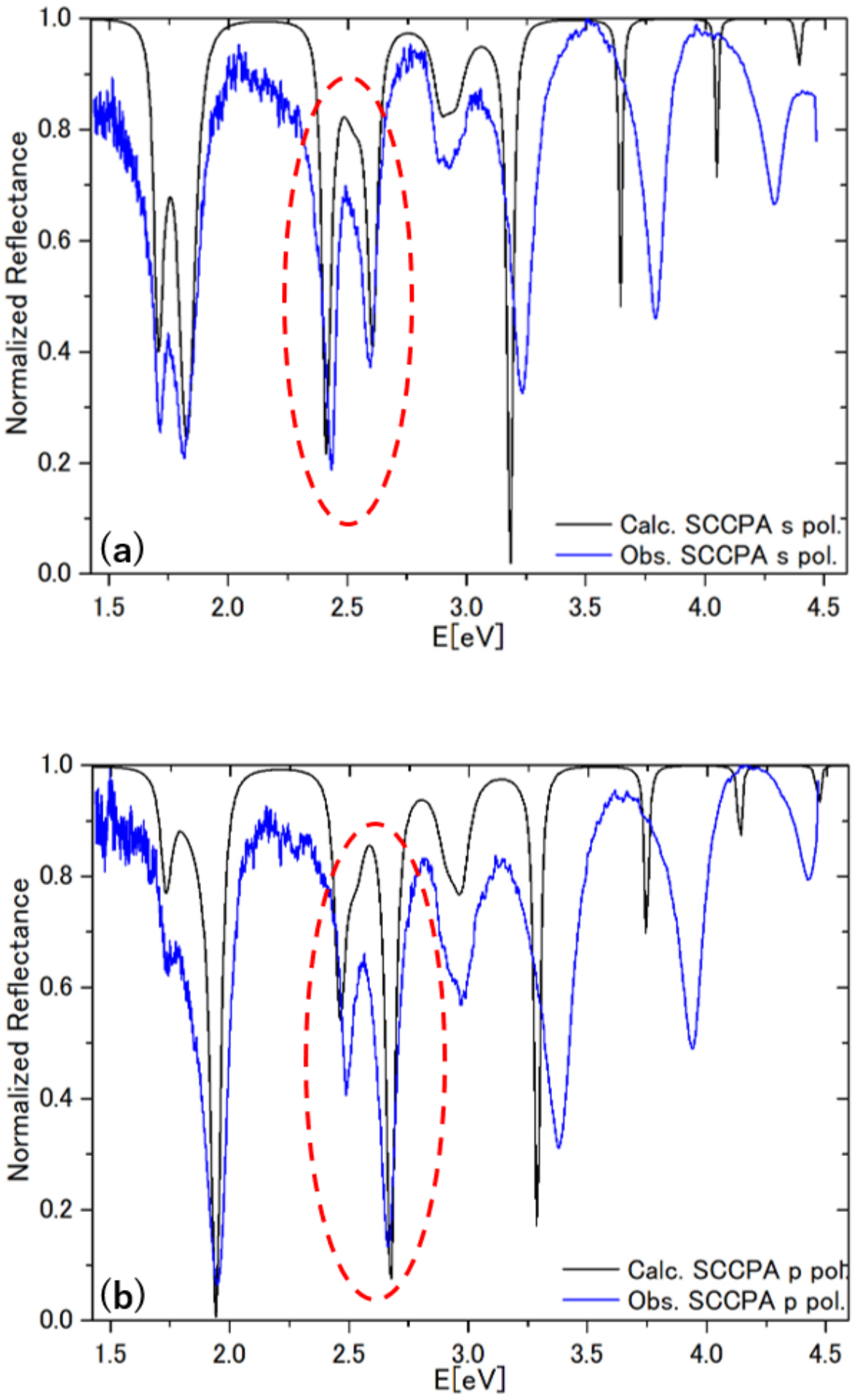

Fig. 4. Measured normalized reflection spectra and calculated SCCPA reflectance spectra of the TPPS-doped PVP film for (a) s- and (b) p-polarized light. The spectra were calculated at an incidence angle of 88° and a film thickness of 1230 nm, with $(n_e = n_o - 0.010)$ used for the p-polarized calculation.

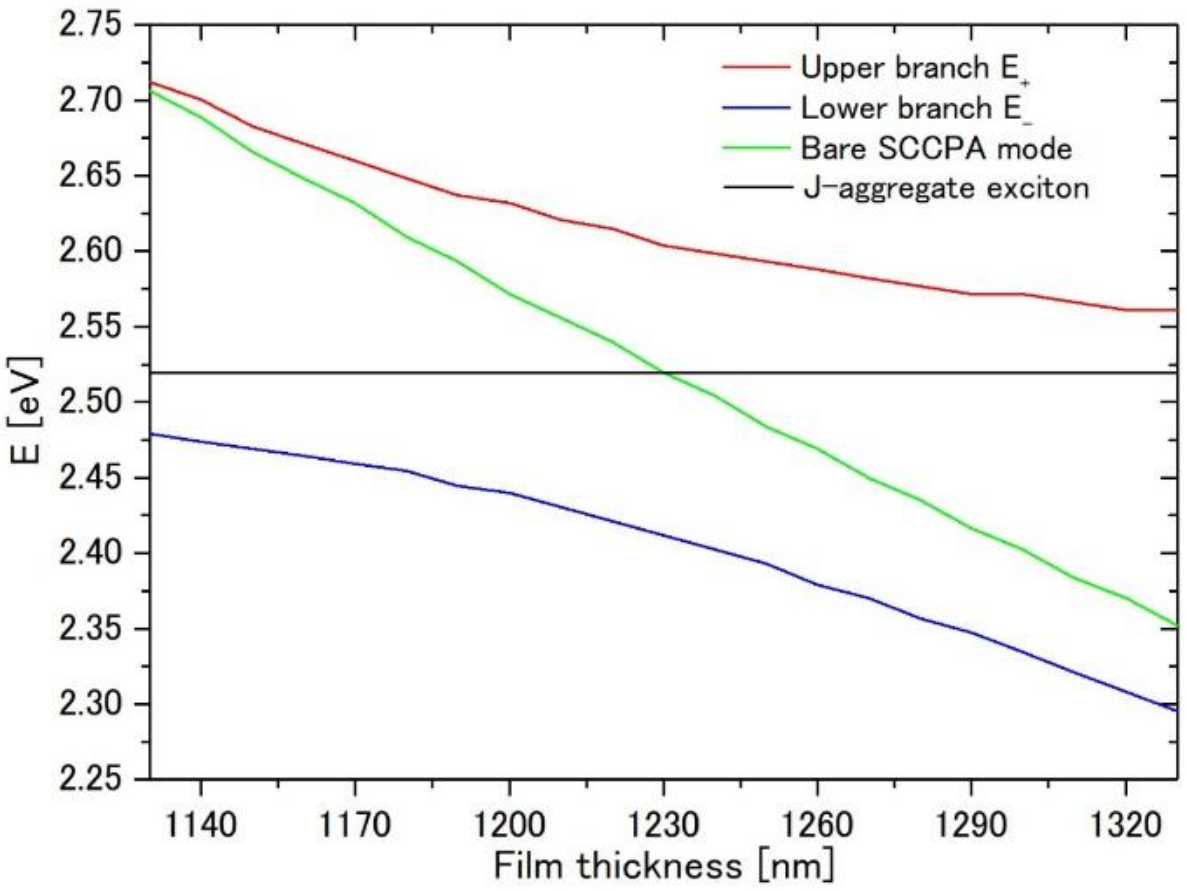

Fig. 5. Energies of the upper (E+) and lower (E-) branches extracted from the calculated reflectance dips for s-polarized light as a function of film thickness, showing an avoided crossing near the resonance between the bare SCCPA mode and the TPPS J-aggregate exciton.

## AUTHOR DECLARATIONS

### Conflict of Interest

The authors have no conflicts to disclose.

### Author Contributions

**Mayu Hasegawa:** Conceptualization; Data curation; Formal analysis; Investigation; Methodology; Software; Validation; Visualization; Writing – original draft; Writing – review & editing. **Kazuaki Nakata:** Writing – review & editing. **Kyohei Yamashita:** Methodology; Writing – review & editing. **Takayoshi Kobayashi:** Writing – review & editing. **Eiji Tokunaga:** Conceptualization; Methodology; Funding acquisition; Supervision; Writing – review & editing.

## DATA AVAILABILITY

The data that support the findings of this study are available within the article.